\documentclass[aps,superscriptaddress,amsmath,amssymb,twocolumn,showpacs,floatfix,reprint]{revtex4-2}
\usepackage{bm}
\usepackage{graphicx}
\usepackage[colorlinks=true, urlcolor=blue, linkcolor=blue, citecolor=blue, pdftex]{hyperref}
\usepackage[capitalise]{cleveref}
\usepackage{multirow}
\usepackage{float}
\usepackage{braket}

\begin{document}

\title{Neural-Network Backflow Resonating Valence Bond States \\ for Frustrated Quantum Spin Systems}

\author{Luciano Loris Viteritti}
\thanks{These authors contributed equally to this work.}
\affiliation{Institute of Physics, \'{E}cole Polytechnique F\'{e}d\'{e}rale de Lausanne (EPFL), CH-1015 Lausanne, Switzerland}
\email{luciano.viteritti@epfl.ch}

\author{Alessandro Sinibaldi}
\thanks{These authors contributed equally to this work.}
\affiliation{Institute of Physics, \'{E}cole Polytechnique F\'{e}d\'{e}rale de Lausanne (EPFL), CH-1015 Lausanne, Switzerland}

\author{Riccardo Rende}
\affiliation{Center for Computational Quantum Physics, Flatiron Institute, 162 5th Avenue, New York, NY 10010}
\email{rrende@flatironinstitute.org}
\date{\today}

\begin{abstract}
We introduce a new class of neural-network quantum states (NQS) that generalizes resonating valence bond (RVB) states, standard descriptions of quantum spin liquids, through a learned backflow transformation of the pairing matrix.
The resulting ansatz reaches the exact ground state of two models on which traditional NQS, which map each spin configuration \textit{directly} to its amplitude, typically fail, namely the Kitaev honeycomb model, which hosts a quantum spin liquid, and the rotated cluster model, whose long-range conditional correlations hinder the optimization.
Moreover, this construction allows us to exploit physically motivated RVB states as a mean-field bias for the backflow pairing matrix, guiding the optimization toward an expected phase.
Specifically, with the $\mathbb{Z}_2$ Dirac spin liquid as bias, we obtain a new state-of-the-art variational energy for the $J_1$-$J_2$ Heisenberg model on the $10\times10$ square lattice at $J_2/J_1=0.5$.
Our construction extends naturally to other strongly correlated spin systems, such as the Kitaev-Heisenberg model, and, with a projector that only excludes doubly occupied sites, to doped Mott insulators.
\end{abstract}

\maketitle

\emph{Introduction.}
Since Anderson’s seminal proposals~\cite{anderson1973, anderson1987}, resonating valence bond (RVB) theory has provided a central framework for studying quantum spin liquids in frustrated magnets and a theoretical basis for high-$T_c$ superconductivity. 
In this picture, the wave function is a linear superposition of states in which all spins are paired into valence bonds of singlet states~\cite{balents2010, savary2016}. In its fermionic formulation, physical spin wave functions are constructed using the Abrikosov representation of spin-$1/2$ operators~\cite{abrikosov1965scattering} and Gutzwiller projection onto the subspace with exactly one fermion per site~\cite{gros1989}. The large quantum superposition among different arrangements of valence bonds can suppress magnetic long-range order and stabilize quantum spin liquids with long-range entanglement and fractionalized excitations, including phases with topological order~\cite{savary2016}.

Variational RVB states are obtained by Gutzwiller projection of the ground state of an auxiliary quadratic fermionic Hamiltonian, whose hopping and pairing amplitudes are physically interpretable parameters that determine whether the projected state is magnetically ordered or disordered~\cite{becca2017book, hu2013, iqbal2016, capello2005variational, tahara2008variational}. Optimizing these parameters with variational Monte Carlo~\cite{becca2017book}, Capriotti et al.~\cite{capriotti2001} showed that such states accurately describe strongly frustrated spin systems. For the Kitaev honeycomb model~\cite{kitaev2006}, the description is even exact: its ground state, a paradigmatic quantum spin liquid, is itself a projected fermionic state. Such exact representations are, however, exceptional: in general, the accuracy of a single projected state is limited, and two established approaches are used to improve it. The first applies Lanczos steps~\cite{becca2015lanczos}, which systematically lower the energy, but each step multiplies the computational cost by a factor proportional to the system size. The second multiplies the projected wave function by a neural-network correlator~\cite{becca2019neuralgutz,nomura2021prx}.

\begin{figure}[t]
  \begin{center}
\centerline{\includegraphics[width=\columnwidth]{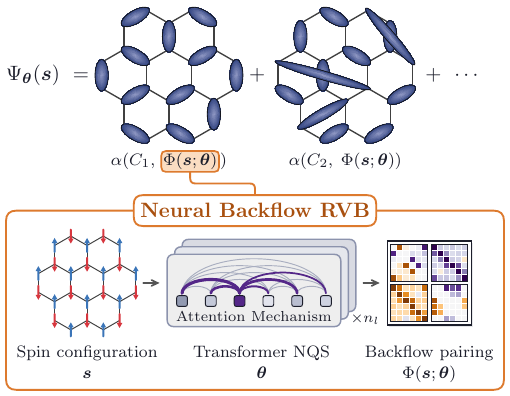}}
\caption{\label{fig:artistic_figure_sign}
    Amplitude of the neural backflow RVB state on the spin configuration $\bm{s}$.
    Each term in the sum is a valence-bond state specified by a covering $C_i$ of the lattice, in which every site belongs to exactly one bond (blue ellipses), with a corresponding coefficient $\alpha$.
    The coefficients $\alpha$ depend on the coverings $C_i$ and on the backflow pairing matrix $\Phi(\bm{s};\bm{\theta})$, generated by a neural network with parameters $\bm{\theta}$ acting on the spin configuration $\bm{s}$.}
  \end{center}
\end{figure}

In this Letter, we propose a different strategy to systematically improve this description: a neural network makes the pairing matrix of the RVB state dependent on the spin configuration, in the spirit of a backflow transformation, so that correlations enter directly in the superposition amplitudes of the RVB state (see \cref{fig:artistic_figure_sign}). 
This strategy builds on the backflow idea, which Feynman and Cohen introduced in continuous space~\cite{feynman1956} by replacing each particle coordinate with an effective coordinate that depends on the positions of all surrounding particles. In lattice models, the orbitals are instead modified according to the occupations of nearby sites~\cite{tocchio2008}, and neural networks now provide a general, systematically improvable parametrization of these corrections~\cite{luo2019}.
Applied to spin systems, this strategy departs from standard neural-network quantum states (NQS)~\cite{carleo2017}, in which the neural network maps each spin configuration \textit{directly} to its amplitude.
Those based on deep architectures, such as residual convolutional neural networks~\cite{chen2024, roth2023GCNN} and transformers~\cite{viteritti2023,rende2024,viteritti2025, rende2026scaling}, achieve state-of-the-art variational energies on frustrated spin model benchmarks. By construction, however, they do not exploit the description in terms of auxiliary fermions that is natural for different classes of states, such as quantum spin liquids. Our approach instead uses these fermions as an intermediate representation. The neural network maps the spin configuration to a backflow pairing matrix, which in turn defines the spin amplitude.
Specifically, this pairing matrix is generated by a translationally equivariant transformer, following the Symmetry-Preserving Backflow Pairing (SBP) ansatz~\cite{rende2026sbp}, which achieved state-of-the-art variational energies for the doped $t$-$t'$ Hubbard model~\cite{chen2026extreme,rende2026sbp}. The same class of variational wave functions thus describes both fermionic and spin systems, and for spins the only difference is the Gutzwiller projection onto configurations with exactly one fermion per site.

To assess the advantages of this formulation, we first consider two models that are challenging for standard NQS in the spin basis. These are the Kitaev honeycomb model~\cite{kitaev2006}, whose quantum spin liquid ground state admits an exact projected-fermion representation, and the rotated cluster model~\cite{yang2024}, whose ground state has long-range conditional correlations. In both cases, our wave function reaches the exact ground state, whereas standard NQS remain far from it. We then turn to the $J_1$-$J_2$ Heisenberg model on the square lattice~\cite{hu2013, nomura2021prx, rende2024, chen2024}, the standard benchmark of frustrated magnetism, for which we obtain a state-of-the-art variational energy on the $10\times10$ cluster.

These results suggest that introducing neural-network backflow into the pairing matrix of auxiliary fermions offers a promising route to accurate ground-state calculations in frustrated magnets.

\emph{The wave function.}
We consider quantum spin-$1/2$ models on a lattice with $N$ sites. In the Abrikosov fermionic representation~\cite{abrikosov1965scattering,savary2016}, the spin operators are written as
$\hat S_i^\alpha=\frac12\sum_{\sigma\sigma'}
\hat f^\dagger_{i\sigma}\tau^\alpha_{\sigma\sigma'}
\hat f_{i\sigma'}$,
where $\alpha\in\{x,y,z\}$, $\sigma,\sigma'\in\{\uparrow,\downarrow\}$, and $\tau^\alpha$ are the Pauli matrices.
For a spin configuration $\bm{s}=(s_1,\ldots,s_N)$ with $s_i\in\{\uparrow,\downarrow\}$, we fix the ordering of the basis states as
$|\bm{s}\rangle=\hat f^\dagger_{1s_1}\hat f^\dagger_{2s_2}\cdots\hat f^\dagger_{Ns_N}|0\rangle$.
The physical spin Hilbert space includes the fermionic configurations with exactly one fermion per site and
it is selected by applying the Gutzwiller projector
$\hat{\mathcal{P}}_G=\prod_i\hat n_i(2-\hat n_i)$,
with $\hat n_i=\sum_\sigma\hat f^\dagger_{i\sigma}\hat f_{i\sigma}$.

Our starting point is an RVB state that allows both singlet and triplet pairing~\cite{bajdich2006}
\begin{equation}
    \ket{\text{RVB}} =  \, \hat{\mathcal{P}}_G \Big( \sum_{i,j=1}^{N} \sum_{\sigma,\sigma'} \Phi^{\sigma\sigma'}_{ij} \, \hat{f}^{\dagger}_{i\sigma} \hat{f}^{\dagger}_{j\sigma'} \Big)^{N/2} | 0 \rangle \,, \label{eq:rvb_state}
\end{equation}
where $\ket{0}$ indicates the fermionic vacuum and $\Phi$ is a $2N\times2N$ skew-symmetric matrix,
$\Phi_{ij}^{\sigma\sigma'}=-\Phi_{ji}^{\sigma'\sigma}$.
Expanding \cref{eq:rvb_state} gives
$|\mathrm{RVB}\rangle=\sum_C\alpha(C,\Phi)|C\rangle$, where $\ket{C}$ is a valence bond solid state specified by a complete covering $C$ of the lattice with $N/2$ bonds, with each bond hosting either a singlet or a triplet state.
The weight $\alpha(C,\Phi)$ can be computed by combining the entries of $\Phi$ according to the pairing of indices given by $C$~\cite{savary2016, becca2017book}.

In standard variational Monte Carlo approaches~\cite{becca2017book}, the entries of the pairing matrix $\Phi$ are optimized variationally, either by treating them as independent parameters~\cite{tahara2008variational} or by deriving them from the ground state of an auxiliary quadratic fermionic Hamiltonian with variational hopping and pairing amplitudes~\cite{capriotti2001,hu2013,becca2017book}.

In this work, we extend the representational power of standard RVB variational approaches by introducing backflow correlations into the pairing matrix. 
In practice, this consists of making the pairing matrix dependent on the full spin configuration $\bm{s}$ through a transformation dependent on a set of parameters $\bm{\theta}$. 
This, schematically depicted in~\cref{fig:artistic_figure_sign}, generalizes the state in \cref{eq:rvb_state} to a more expressive class of states, while retaining conventional RVB states as the configuration-independent limit. 
The backflow RVB variational wave function then reads
\begin{equation} \Psi_{\bm{\theta}}(\bm{s}) = \langle \bm{s} | \, \hat{\mathcal{P}}_G \Big( \sum_{i,j=1}^{N} \sum_{\sigma,\sigma'} \Phi^{\sigma\sigma'}_{ij}(\bm{s};\bm{\theta}) \, \hat{f}^{\dagger}_{i\sigma} \hat{f}^{\dagger}_{j\sigma'} \Big)^{N/2} | 0 \rangle \, .
\label{eq:sbpf_state}
\end{equation}
As in the conventional RVB case, the amplitude associated to the state in \cref{eq:sbpf_state} is, up to a constant, evaluated as a Pfaffian:
\begin{equation} 
\Psi_{\bm{\theta}}(\bm{s}) = \mathrm{Pf} \big[ \Phi^{s_i s_j}_{ij}(\bm{s}; \bm{\theta}) \big]_{i,j=1}^{N} \, . 
\label{eq:sbpf_pf} \end{equation}

We parametrize $\Phi(\bm{s};\bm{\theta})$ with a neural network. Pfaffian wave functions augmented by neural networks have been previously used for interacting fermions in the hidden-fermion formalism~\cite{chen2026hfps}. Here, we adapt to Pfaffians the SBP ansatz introduced for fermionic models in Ref.~\cite{rende2026sbp} and further explored in Ref.~\cite{chen2026extreme}:
\begin{equation} 
\Phi^{\sigma\sigma'}_{ij}(\bm{s};\bm{\theta}) = \zeta_{ij} \sum_{k=1}^{d} y^{\sigma}_{ik}(\bm{s}) \, K^{\sigma\sigma'}_{i-j,k} \, y^{\sigma'}_{jk}(\bm{s}) \, , \label{eq:pairing}
\end{equation}
where $y^{\uparrow}_{i}(\bm{s})$ and $y^{\downarrow}_{i}(\bm{s})$ are $d$-dimensional vectors assigned to site $i$ by a translationally equivariant transformer (refer to \textit{End Matter} for additional details), and $\zeta_{ij}=\pm1$ are fixed signs. Because of the gauge redundancy of the fermionic representation, these signs are not unique, and they are chosen so that the projected state has the desired momentum~\cite{wen2002}. The configuration-independent kernel $K$ corresponds to
\begin{equation} 
K^{\sigma\sigma'}_{i-j,k} = W^{\sigma\sigma'}_{k}(\bm{R}_i-\bm{R}_j) \, \exp\!\big(-R_{ij}/\lambda^{\sigma\sigma'}\big) \, , \label{eq:kernel} \end{equation}
where $\bm{R}_i$ is the vector identifying site $i$ on the lattice and $R_{ij}=|\bm{R}_i - \bm{R}_j|$ is the Euclidean distance between sites $i$ and $j$.
The weights $W$, the length scales $\lambda$, and the parameters of the transformer generating the vectors $y_i^\sigma(\bm{s})$ together constitute the trainable parameters $\bm{\theta}$ of the neural backflow RVB state.
We impose $K_{j-i,k}^{\sigma'\sigma}=-\zeta_{ij}\zeta_{ji}K_{i-j,k}^{\sigma\sigma'}$
to ensure that the pairing matrix is skew-symmetric.
Thus $K^{\uparrow\downarrow}$ fixes $K^{\downarrow\uparrow}$, while $K^{\uparrow\uparrow}$ and $K^{\downarrow\downarrow}$ are odd under exchange of the sites if $\zeta_{ji}=\zeta_{ij}$ and even if $\zeta_{ji}=-\zeta_{ij}$.

\begin{figure}[t]
  \begin{center}
\centerline{\includegraphics[width=\columnwidth]{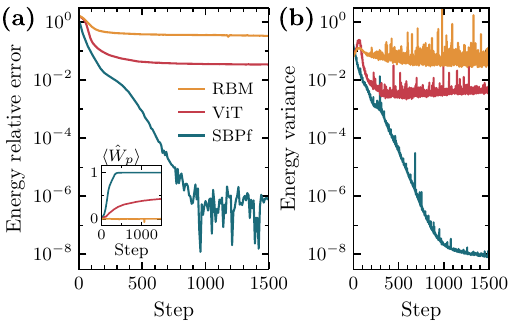}}
\caption{\label{fig:kitaev} Ground-state optimization of the Kitaev model [see~\cref{eq:kitaev}] at $K_x = K_y = K_z = 1$ on $N = 128$ sites for the RBM~\cite{carleo2017}, the ViT~\cite{viteritti2023,viteritti2025}, and the SBPf state proposed in this work. \textbf{(a)} Relative energy error $|E - E_0|/|E_0|$ as a function of the optimization step, where $E_0/N = -0.19683568$ is the exact ground-state energy per site. Inset: expectation value of the flux operator, $\langle \hat{W}_p \rangle$, over the same steps. \textbf{(b)} Energy variance per site as a function of the optimization step.
    }
  \end{center}
\end{figure}

The variational spin state in \cref{eq:sbpf_state} with the pairing matrix in \cref{eq:pairing} is an eigenstate of the translations by construction. However, the fermionic state from which it is projected does not need to be: since the fermionic representation of the spins has a gauge redundancy~\cite{baskaran1988,affleck1988,lee2006}, it is enough that it is invariant under the translations combined with a gauge transformation~\cite{wen2002}, which only multiplies the projected state by a constant. The choice of the signs $\zeta_{ij}$ for the different models is discussed in the \textit{End Matter}.

In the following we refer to the state defined by \cref{eq:sbpf_state,eq:pairing} as Symmetry-Preserving Backflow Pairing Pfaffian (SBPf).
When the ground state lies in the $S^z_{\mathrm{tot}}=0$ sector, we may simplify this parametrization by retaining only opposite-spin pairing, $\Phi^{\uparrow\uparrow}=\Phi^{\downarrow\downarrow}=0$.
This reduces the Pfaffian amplitude to a determinant, up to a sign fixed by the basis ordering, and lowers the computational cost of its evaluation. In this case the ansatz reduces to the SBP form of Ref.~\cite{rende2026sbp} (see \textit{End Matter} for details).
We remark that all the previous discussion can be easily generalized to the case of a lattice divided into $N_u$ unit cells and $n_b>1$ sites per cell, such that $N=n_b N_u$.

\emph{Kitaev model.} As a first system, we consider the Kitaev model on the honeycomb lattice~\cite{kitaev2006},
\begin{equation}
\hat{H} = \sum_{\gamma=x,y,z} K_{\gamma} \sum_{\langle ij \rangle_{\gamma}} \hat{S}^{\gamma}_{i} \hat{S}^{\gamma}_{j} \, ,
\label{eq:kitaev}
\end{equation}
where $\langle ij \rangle_{\gamma}$ denotes nearest-neighbor bonds of type $\gamma$, each type corresponding to one of the three bond orientations.
For each hexagonal plaquette $p$ we define the flux operator $\hat{W}_p = \prod_{i \in p} \hat{\sigma}^{\gamma_i}_{i}$, where $\hat{\sigma}^{\gamma}_{i} = 2\hat{S}^{\gamma}_{i}$ and $\gamma_i$ is the type of the bond at site $i$ that points out of $p$.
The flux operators commute with $\hat{H}$ and with one another, so the Hilbert space splits into sectors labeled by the eigenvalues $W_p = \pm 1$ (for a detailed discussion on the symmetries of the Kitaev model see Refs.~\cite{kitaev2006}).
The ground state lies in the flux-free sector, $W_p = +1$ for all $p$ and, at the isotropic point $K_x = K_y = K_z$, it is a gapless $\mathbb{Z}_2$ spin liquid~\cite{kitaev2006}.

In \cref{fig:kitaev} we show the ground-state optimization of~\cref{eq:kitaev} at $K_x = K_y = K_z = 1$ for three NQS ansätze: the restricted Boltzmann machine (RBM)~\cite{carleo2017}, the vision transformer (ViT) wave function of Refs.~\cite{viteritti2023,viteritti2025}, and the SBPf state proposed in this work.
All optimizations start from random parameters.
Since a random initialization tends to get stuck in states with $\langle \hat{W}_p \rangle \approx 0$, we instead optimize the modified Hamiltonian $\hat{H} + g \sum_p (1 - \hat{W}_p)$ with $g = 0.05$.
Because the flux operators commute with $\hat{H}$ and the added term vanishes in the flux-free sector while being positive in all others, the modified Hamiltonian has the same ground state and ground-state energy as $\hat{H}$.

As shown in Fig.~\ref{fig:kitaev}(a), both the RBM and the ViT remain far from the exact energy, with errors of order $10^{-1}$ and $10^{-2}$, respectively, and neither reaches the flux-free sector: as the inset shows, $\langle \hat{W}_p \rangle$ stays close to zero for the RBM and grows only slowly for the ViT.
In contrast, the SBPf state converges to the exact energy with a relative error of order $10^{-6}$, and $\langle \hat{W}_p \rangle = 1$ to within $10^{-5}$.
The energy variance per site in \cref{fig:kitaev}(b), which is a measure of the accuracy of the variational calculations, confirms this picture: it remains large for the RBM and the ViT, whereas for the SBPf state it decreases by seven orders of magnitude, down to $10^{-8}$.

The ground state of \cref{eq:kitaev} can be written as the Gutzwiller projection of a mean field Pfaffian state~\cite{kurita2015kitaev}, and is therefore exactly representable by the state in \cref{eq:sbpf_state} with a configuration-independent pairing matrix. However, an exact representation does not guarantee that a variational optimization finds it~\cite{yang2024}. The important point is that the SBPf state reaches the exact ground state within the specific parametrization of the pairing matrix in \cref{eq:pairing,eq:kernel}, through a stochastic optimization starting from a random initialization of the variational parameters. This makes our approach promising for accurate studies of extensions of the Kitaev model whose ground states have no known exact representation, such as the Kitaev model in a magnetic field~\cite{jiang2011,zhu2018,gohlke2018,hickey2019, niravkumar2019} and the Kitaev-Heisenberg model~\cite{jackeli2009,chaloupka2010,chaloupka2013}.

\emph{Rotated cluster model.} As a second application, we consider the rotated cluster model of Ref.~\cite{yang2024}, in its periodic version on a ring of $N$ sites,
\begin{equation}
\hat{H}(\phi) = -\sum_{i=1}^{N} \hat{\tau}^{x}_{i-1} \hat{\tau}^{z}_{i} \hat{\tau}^{x}_{i+1} \, ,
\label{eq:cluster}
\end{equation}
with $\hat{\tau}_{0}\equiv\hat{\tau}_{N}$ and $\hat{\tau}_{N+1}\equiv\hat{\tau}_{1}$. Here $\hat{\tau}^{x}_{i} = \cos\phi \, \hat{\sigma}^{x}_{i} + \sin\phi \, \hat{\sigma}^{z}_{i}$ and $\hat{\tau}^{z}_{i} = \cos\phi \, \hat{\sigma}^{z}_{i} - \sin\phi \, \hat{\sigma}^{x}_{i}$ are the Pauli matrices rotated by an angle $0 \le \phi \le \pi/2$ around the $y$ axis~\footnote{The angle $\phi$ corresponds to the angle $\theta$ of Ref.~\cite{yang2024} in the convention of its Appendix~D, $\hat R_y(\theta)=e^{-i\theta\hat{\sigma}^y/2}$.}.
Ref.~\cite{yang2024} considers an open chain, whose boundary terms break translational symmetry. Since the SBPf state is an eigenstate of translations by construction, we choose to work instead on a ring with periodic boundary conditions, where $\hat{H}(\phi)$ is translation invariant and its ground state has zero momentum. As shown below, the choice of boundary conditions does not change the phenomenology observed in Ref.~\cite{yang2024}.
Since $\hat{H}(\phi)$ is unitarily equivalent to $\hat{H}(0)$, the angle $\phi$ leaves the spectrum unchanged with a ground-state energy of $E_0=-N$ for each $\phi$~\cite{yang2024}. It only changes the basis in which the ground state is expressed, and hence the conditional correlations of its Born probability distribution in the computational basis~\cite{yang2024}.
At $\phi=\pi/2$, the probability distribution is uniform and the conditional correlations vanish.
For $0<\phi<\pi/2$, the conditional mutual information decays exponentially with the distance, with a length that diverges for $\phi \to 0$~\cite{yang2024}.
For every $\phi$, the ground state of~\cref{eq:cluster} is a matrix product state of small bond dimension, and can therefore be represented exactly by a recurrent neural network (RNN)~\cite{sharir2022neural,wu2023tensor, moss2025square, hibat2020recurrent}.
Despite the existence of exact representations, Ref.~\cite{yang2024} showed that finding one variationally becomes increasingly difficult as $\phi\to0$, where the conditional correlations become long-ranged.
Here we show that conventional NQS display the same behavior on the ring, whereas the SBPf learns the ground state to numerical precision at every value of $\phi$.
\begin{figure}[t]
  \begin{center}
\centerline{\includegraphics[width=\columnwidth]{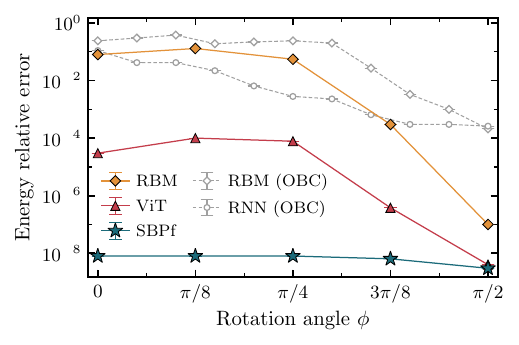}}
\caption{\label{fig:cluster}
Relative error of the variational energy $|E-E_0|/|E_0|$ versus the rotation angle $\phi$ for the rotated cluster model [\cref{eq:cluster}] with $N=64$, obtained with the SBPf state, the ViT, and an RBM. The exact ground-state energy is $E_0=-N$.
Empty markers indicate the RNN and RBM results of Ref.~\cite{yang2024} on the open chain, shown for comparison.
    }
  \end{center}
\end{figure}

In \cref{fig:cluster} we show the relative error on the ground-state energy for $N=64$ for several variational wave functions.
On the open chain, the error of the RNN and RBM states of Ref.~\cite{yang2024} grows as $\phi$ decreases, reaching order $10^{-1}$ at $\phi=0$.
On the ring, the RBM and the ViT follow the same trend, showing that the difficulty is not an artifact of the open boundary conditions.
In contrast, the SBPf state reaches the exact ground state at all the angles considered, including $\phi=0$, with a relative error below $10^{-8}$, i.e., at numerical precision.
Importantly, this is always achieved starting from a random initialization of the variational parameters.
Long-range conditional correlations, which have been suggested to hinder the variational optimization of NQS~\cite{yang2024}, are therefore not an intrinsic obstacle for a neural network that acts in the fermionic representation rather than in the spin basis directly.

\emph{$J_1$-$J_2$ Heisenberg model.}
As a last application, we consider the spin-$1/2$ $J_1$-$J_2$ Heisenberg model on a square lattice,
\begin{equation} \hat{H} = J_1 \sum_{\langle ij \rangle} \hat{\bm{S}}_i \cdot \hat{\bm{S}}_j + J_2 \sum_{\langle\langle ij \rangle\rangle} \hat{\bm{S}}_i \cdot \hat{\bm{S}}_j \, , \label{eq:j1j2} \end{equation}
where $\langle ij \rangle$ and $\langle\langle ij \rangle\rangle$ denote nearest- and next-nearest-neighbor pairs, respectively. Around $J_2/J_1 \approx 0.5$ the frustration suppresses the N\'eel order and gives rise to an intermediate nonmagnetic phase, which has been investigated with both analytical~\cite{chandra1988largeS,sachdev1991largeN,senthil2004deconfined, cysne2015} and numerical approaches~\cite{hu2013,gong2014,wang2018,nomura2021prx,liu2022,qian2024} and is particularly challenging to describe.
Specifically, the point $J_2/J_1=0.5$ has thus become the standard benchmark of frustrated magnetism for variational wave functions~\cite{choo2019,nomura2021prx,chen2024,rende2024}.
We study the $10\times10$ cluster ($N=100$ sites) with periodic boundary conditions, for which accurate reference energies are available (see \cref{tab:j1j2}).
For this application, since the ground state has zero total magnetization $S_{\text{tot}}^z = 0$, we restrict the pairing function to opposite-spin pairs. With this restriction, the SBPf ansatz reduces to the SBP state of Ref.~\cite{rende2026sbp} (see \textit{End Matter}).

\begin{figure}[t]
  \begin{center}
\centerline{\includegraphics[width=\columnwidth]{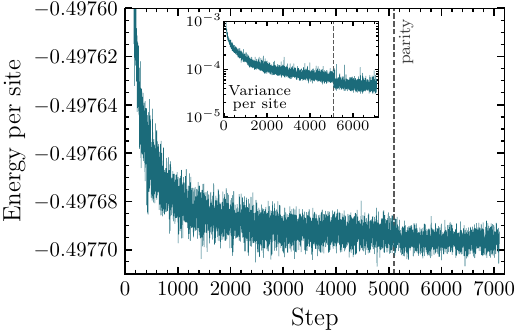}}
\caption{\label{fig:j1j2}
    Variational energy per site versus optimization step for the $J_1$--$J_2$ Heisenberg model at $J_2/J_1=0.5$ on the $10\times10$ square lattice, using the SBP state with $\mathbb{Z}_2$ DSL bias.
    From step $100$, the state is projected onto the trivial ($A_1$) representation of $C_{4v}$, while from step $5100$ (vertical dashed line), it is additionally projected onto the even sector of the parity operator.
    Inset: variance per site along the optimization; its final value, averaged over the last $100$ steps, is $0.0000439(7)$.
    }
  \end{center}
\end{figure}

A key advantage of our ansatz is that a mean-field fermionic state can be added as configuration-independent pairing matrix to the one generated by the network, in order to bias the state toward a desired or expected phase.
As a bias, we take the $\mathbb{Z}_2$ Dirac spin liquid (DSL) of Refs.~\cite{hu2013, wen2002}, a ground-state candidate also supported by Gutzwiller-guided density-matrix renormalization group (DMRG) calculations~\cite{jin2025dirac}.
We add the pairing matrix $g^{\text{DSL}}$, corresponding to the DSL state, to the pairing matrix generated by the network, namely $\Phi^{\uparrow\downarrow}_{ij}(\bm{s};\bm{\theta}) + \beta \, g^{\rm DSL}_{ij}$ and we impose $\Phi^{\uparrow\uparrow}(\bm{s};\bm{\theta})=\Phi^{\downarrow\downarrow}(\bm{s};\bm{\theta})=0$ (refer to \textit{End Matter}). The signs $\zeta_{ij}$ of \cref{eq:pairing} are the same as those of the DSL state~\cite{hu2013}, in order to have a translationally invariant spin state. The coefficient $\beta$ is treated as an additional variational parameter, initialized to $\beta=0.5$ and optimized jointly with the network parameters.

\Cref{fig:j1j2} shows the energy and variance per site during the ground-state optimization.
We impose additional symmetries on the ansatz through quantum-number projection~\cite{nomura2021boltzmann} and throughout the optimization, we use blurred sampling~\cite{wan2026blurred}, which removes the nodal pathologies of the Monte Carlo estimators~\cite{sinibaldi2023unbiasing,krinitsin2026time}.
At convergence, the variance reaches $0.0000439(7)$ per site, and the final energy is $E/N=-0.4976960(3)$.
As \cref{tab:j1j2} shows, this energy is lower than every variational energy previously reported for this cluster.
The DSL-biased SBP state therefore sets a new state of the art for this benchmark.

\begin{table}[t]
\begin{ruledtabular}
\begin{tabular}{cccc}
Energy per site & Wave function & Year & Ref. \\
\hline
$-0.497629(1)$ & RBM+PP & 2021 & \cite{nomura2021prx} \\
$-0.497634(1)$ & ViT & 2024 & \cite{rende2024} \\
$-0.4976764(7)$ & CTWF & 2025 & \cite{chen2025ctwf} \\
$-0.4976921(4)$ & CNN & 2024 & \cite{chen2024} \\
$-0.4976923(2)$ & T-MPS & 2026 & \cite{fan2026} \\
$-0.4976939(2)$ & CNN-MPS & 2026 & \cite{fan2026} \\
$\bm{-0.4976960(3)}$ & \textbf{SBP + DSL} & \textbf{2026} & \textbf{this work} \\
\end{tabular}
\end{ruledtabular}
\caption{\label{tab:j1j2}
      Variational energies per site for the $J_1$--$J_2$ Heisenberg model on the $10\times10$ square lattice with periodic boundary conditions at $J_2/J_1=0.5$, obtained with different variational wave functions.}
\end{table}

\emph{Conclusions.} 
We have introduced a neural backflow generalization of the RVB state for frustrated spin systems, in which a neural network generates the pairing amplitudes from the spin configuration.
The ansatz reduces to a standard RVB state when the pairing is independent of the configuration.
For spin models that are challenging for standard NQS parametrizations, such as the Kitaev honeycomb model and the rotated cluster model, our approach converges to the exact ground state within numerical precision.
This shows that the difficulty long-range conditional correlations pose for NQS, reported in Ref.~\cite{yang2024}, is not intrinsic to variational optimization but stems from how the network parametrizes the state, as similarly pointed out in Ref.~\cite{PhysRevLett.134.079701}.
We have also shown that a mean-field bias can be built into the neural RVB state to steer it toward an expected phase.
With the projected $\mathbb{Z}_2$ Dirac spin liquid as the bias, the neural RVB state reaches the lowest variational energy reported to date for the $J_1$--$J_2$ Heisenberg model at $J_2/J_1=0.5$ on the $10\times10$ cluster.

Since RVB states can describe both magnetically ordered phases and spin liquids, already at the mean-field level~\cite{hu2013,iqbal2016}, they are well suited to frustrated magnets in which these phases compete, such as the Kitaev--Heisenberg model~\cite{chaloupka2010}.
States with long-range conditional correlations in two dimensions, such as rotated graph states on the square lattice~\cite{yang2024}, are another natural test.
Finally, replacing the Gutzwiller projector with one that only excludes doubly occupied sites makes the same construction applicable to doped Mott insulators such as the $t$-$J$ model~\cite{chao1977,zhang1988}, which has been studied with both projected fermionic mean-field states~\cite{paramekanti2001,sorella2002tJ,edegger2007} and, more recently, Gutzwiller-projected NQS~\cite{lange2025tJ,lange2026bilayer,bohler2026su3}.

\begin{acknowledgments}
We thank Antoine Georges for useful discussion.
The numerical simulations in this work were performed with \texttt{tachys}~\cite{tachys}, an open-source JAX~\cite{jax2018github} library for variational Monte Carlo calculations of quantum many-body systems. The source code is publicly available at~\url{https://github.com/tachys-dev/tachys}. 
The Pfaffians are evaluated with \texttt{fermix}~\cite{fermix}. 
All simulations were performed in mixed precision~\cite{solinas2026} using \texttt{tachys}. 
We used Claude Code Fable 5.2 (Anthropic) for code optimization. The authors reviewed and are responsible for all AI assisted code.
AS is supported by the Google PhD Fellowship 2025. LLV is supported by SEFRI under Grant No. MB22.00051 (NEQS - Neural Quantum).
The Flatiron Institute is a division of the Simons Foundation.
\end{acknowledgments}

\bibliography{refs}

\newpage
\clearpage
\section*{END MATTER}
\subsection{Toy model: Jordan-Wigner on the Hubbard chain}
\begin{figure}[b]
  \begin{center}
\centerline{\includegraphics[width=\columnwidth]{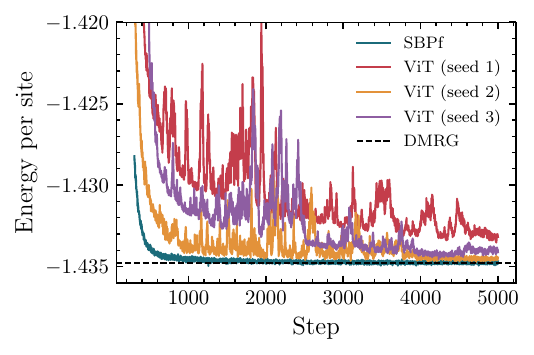}}
\caption{\label{fig:fig1}
Variational energy per site versus optimization step for the spin model of \cref{eq:hubbard_spin} with $N=30$, $t'/t=-0.75$, and $U/t=2$.
The SBPf state is compared with the ViT wave function, optimized from three different random seeds.
The dashed line is the DMRG energy, $E/N=-1.4347614$, obtained with ITensor~\cite{fishman2022itensor} at bond dimension $\chi=10{\,}000$. The first $300$ steps are not shown for better readability.
    }
  \end{center}
\end{figure}

As a toy problem that is challenging for traditional NQS, we consider the spin model obtained by the Jordan-Wigner transformation of the Hubbard chain with nearest- and next-nearest-neighbor hopping on $N$ sites, with periodic boundary conditions and at half filling with $N_{\uparrow}=N_{\downarrow}=N/2$ odd.
Labelling the $2N$ spins by the site $i$ and the species $\eta=\pm1$, the spin Hamiltonian reads
\begin{align}
\label{eq:hubbard_spin}
\hat{H}=&\sum_{i,\eta}\big(-t\hat{S}^{+}_{i,\eta}\hat{S}^{-}_{i+1,\eta}+2t'\hat{S}^{+}_{i,\eta}\hat{S}^{z}_{i+1,\eta}\hat{S}^{-}_{i+2,\eta}+\mathrm{h.c.}\big) \nonumber \\
&+U\sum_{i}\hat{S}^{z}_{i,+1}\hat{S}^{z}_{i,-1} \ .
\end{align}
In \cref{fig:fig1}, we compare the energy optimization of the SBPf state with that of the ViT wave function~\cite{viteritti2023,viteritti2025} for $N=30$, $t'/t=-0.75$, and $U/t=2$.
The SBPf state converges in about $1000$ steps to $E/N=-1.434761(6)$, consistent with the DMRG~\cite{white1992} value $E/N=-1.4347614$.
In contrast, the three ViT optimizations from different initializations fluctuate strongly and end at different higher energies, indicating that they become trapped in distinct local minima.

\begin{figure}[t]
  \begin{center}
\centerline{\includegraphics[width=\columnwidth]{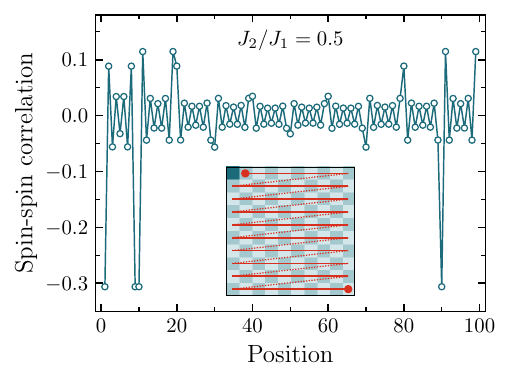}}
\caption{\label{fig:j1j2_corr}
Spin--spin correlations $\langle \hat{\bm{S}}_0 \cdot \hat{\bm{S}}_{R} \rangle$ as a function of the position $R$ for the DSL-biased SBP state optimized to approximate the ground state of the $J_1$--$J_2$ Heisenberg model on the $10 \times 10$ lattice [see~\cref{fig:j1j2}]. 
Inset: the sites are ordered row by row, starting from the neighbor of the reference site $0$ (dark square); the two shades mark the two sublattices.
The statistical errors are smaller than the symbols.
    }
  \end{center}
\end{figure}

\subsection{\texorpdfstring{$J_1$--$J_2$}{J1-J2} Heisenberg Model: Spin-Spin Correlations}
For future benchmark purposes, in \cref{fig:j1j2_corr} we report the translation-averaged spin-spin correlations defined as
\begin{equation}
    \langle \hat{\bm{S}}_0 \cdot \hat{\bm{S}}_{R} \rangle=\frac{1}{N}\sum_{i}\langle \hat{\bm{S}}_i \cdot \hat{\bm{S}}_{i+R} \rangle
\end{equation}
for the DSL-biased SBP state obtained at the end of the ground-state optimization of the $J_1$-$J_2$ Heisenberg model shown in \cref{fig:j1j2}.
The corresponding squared magnetization is $m^2=0.0491(1)$ defined as $m^2=S(\pi,\pi)/N$, where $S(\bm{k}) = \frac{1}{N} \sum_{i,j} e^{i\bm{k}\cdot(\bm{R}_i-\bm{R}_j)} \, \langle \hat{\bm{S}}_i \cdot \hat{\bm{S}}_j \rangle$ is the spin structure factor.  

\subsection{SBP ansatz}
For states with $S^z_{\rm tot}=0$, we can retain only opposite-spin pairs by setting $\Phi^{\uparrow\uparrow}=\Phi^{\downarrow\downarrow}=0$, thus reducing the SBPf ansatz to the SBP state of Ref.~\cite{rende2026sbp}.
Up to a constant factor, the Pfaffian in \cref{eq:sbpf_pf} can then be written as the determinant of an $(N/2)\times(N/2)$ matrix, multiplied by the sign of the permutation that places all up spins before the down spins as required by the site-ordering convention used in this paper:
\begin{equation} 
\Psi_{\bm{\theta}}(\bm{s}) = (-1)^{\sum_{a} r_a} \det \big[ \Phi^{\uparrow\downarrow}_{r_a r'_b}(\bm{s}) \big]_{a,b=1}^{N/2} \, , 
\label{eq:sbp_det} 
\end{equation}
where $r_1<\dots<r_{N/2}$ label the sites occupied by up spins and $r'_1<\dots<r'_{N/2}$ those occupied by down spins.

\subsection{Pairing Signs $\zeta_{ij}$}
For the Kitaev model on the torus, we take the pairing antiperiodic along both lattice vectors $\bm{a}_1$ and $\bm{a}_2$. With the unit cells of the $L\times L$ torus labeled by their coordinates $n_{\mu}=0,\dots,L-1$ along $\bm{a}_{\mu}$, this corresponds to $\zeta_{ij}=(-1)^{m_{ij}}$, where $m_{ij}$ is the number of directions $\mu$ with $n_{\mu}(j)<n_{\mu}(i)$, i.e., along which going from $i$ to $j$ in the positive direction of $\bm{a}_{\mu}$ crosses the boundary of the torus. These signs break the translational symmetry of the fermionic state, but the projected spin state is translationally invariant.

For the rotated cluster state, on the ring with periodic boundary conditions, nontrivial signs $\zeta_{ij}$ are needed to give the SBPf state zero momentum. As for the Kitaev model, we take $\zeta_{ij}=-1$ for $j<i$ and $\zeta_{ij}=1$ otherwise, which makes the pairing antiperiodic around the ring.

\subsection{Transformer Architecture}
\label{sec:architecture}

The backflow pairing matrix is constructed with a translationally equivariant transformer architecture~\cite{viteritti2023, viteritti2025}. The input spin configuration is processed as a sequence of $N$ tokens, one for each site, unlike the fermionic SBP ansatz, where the sequence contains $2N$ tokens~\cite{rende2026sbp}. Each local spin $s_i$ is embedded into a vector $\boldsymbol{x}_i \in \mathbb{R}^d$ through a learnable embedding, and the resulting sequence $(\boldsymbol{x}_1,\dots,\boldsymbol{x}_N)$ is processed by a stack of $n_l$ layers, each combining a factored self-attention mechanism~\cite{rende2025queries} with spatial bias~\cite{viteritti2026approaching, baldelli2026large, gaggioli2026accurate} and a fully connected network. The output sequence $(\boldsymbol{y}_1,\dots,\boldsymbol{y}_N)$, with $\boldsymbol{y}_i \in \mathbb{R}^d$, is then mapped into the two vectors entering \cref{eq:pairing} by two independent fully connected networks, each with one hidden layer of size $4d$ and GELU activation, namely $\boldsymbol{y}^{\uparrow}_{i} = \mathrm{FF}_{\uparrow}(\boldsymbol{y}_i)$ and $\boldsymbol{y}^{\downarrow}_{i} = \mathrm{FF}_{\downarrow}(\boldsymbol{y}_i)$. 

We use $n_l=4$ ($n_l=6$) layers, $h=12$ heads, and embedding dimension $d=72$ for the Kitaev (rotated cluster) model. For the $J_1$-$J_2$ Heisenberg model, we use $n_l=16$ layers, $h=14$ heads, and $d=84$, which on the $10\times10$ cluster gives $P=1{\,}297{\,}242$ variational parameters.

\end{document}